\documentclass[11pt,a4paper]{amsart}

\usepackage[T1]{fontenc}
\usepackage[utf8]{inputenc}
\usepackage{csquotes}

\usepackage{amsmath,amssymb}
\usepackage{amsthm}
\usepackage{mathtools}
\usepackage{booktabs}
\usepackage{array}
\usepackage{tabularx}
\usepackage{xcolor}
\usepackage[hyphens]{url}

\usepackage[
  backend=biber,
  style=numeric-comp,
  sorting=none,
  maxbibnames=6,
  doi=true,
  url=true
]{biblatex}
\usepackage[
  colorlinks=true,
  linkcolor=blue!70!black,
  citecolor=green!50!black,
  urlcolor=blue,
  breaklinks=true
]{hyperref}
\usepackage{cleveref}
\theoremstyle{definition}
\newtheorem{definition}{Definition}[section]
\theoremstyle{plain}
\newtheorem{theorem}{Theorem}[section]
\newtheorem{proposition}[theorem]{Proposition}
\newtheorem{lemma}[theorem]{Lemma}

\theoremstyle{remark}

\usepackage{etoolbox}
\AtBeginEnvironment{proposition}{\crefalias{theorem}{proposition}}
\AtBeginEnvironment{lemma}{\crefalias{theorem}{lemma}}
\AtBeginEnvironment{corollary}{\crefalias{theorem}{corollary}}
\AtBeginEnvironment{remark}{\crefalias{theorem}{remark}}

\newcommand{\concat}{\mathbin{\|}}
\newcommand{\PQ}{\mathrm{PQ}}
\newcommand{\Trad}{\mathrm{T}}
\newcommand{\ssPQ}{\mathit{ss}_{\PQ}}
\newcommand{\ssT}{\mathit{ss}_{\Trad}}

\newcommand{\ctT}{\mathit{ct}_{\Trad}}
\newcommand{\pkT}{\mathit{pk}_{\Trad}}

\makeatletter
\renewcommand{\paragraph}{%
  \@startsection{paragraph}{4}{\z@}%
    {.5\baselineskip \@plus .2\baselineskip \@minus .1\baselineskip}%
    {-.5em}%
    {\normalfont\bfseries}%
}
\makeatother

\newcommand{\SHA}{\mathrm{SHA3\text{-}256}}

\newcommand{\gap}{\operatorname{gap}}
\newcommand{\GL}{\Gamma_{\mathrm{L}}}
\newcommand{\Gp}{\Gamma_{\|}}

\hypersetup{
  pdftitle={Comparing Hybrid KEM Combiners Across Component Pairs},
  pdfauthor={Mohammadreza Khellat and Soroosh Nasoori}
}
\title[Comparing Hybrid KEM Combiners]{Comparing Hybrid KEM
Combiners Across Component Pairs}
\author{Mohammadreza Khellat}
\address{Beavernets Technologies}
\email{mkhellat@beavernets.com}
\author{Soroosh Nasoori}
\address{Beavernets Technologies}
\email{sorooshn@beavernets.com}

\begin{document}

\begin{abstract}
\noindent
A post-quantum/traditional hybrid KEM \(\Gamma[\Pi_{\PQ},\Pi_{\Trad}]\)
applies a combiner \(\Gamma\) to a pair of component KEMs, and
combiners are compared by what they cost and what they leave to an
adversary.
Such a comparison is always made at some pair.
If changing the pair can reverse which combiner is larger, the
comparison is about that pair rather than about the combiners.
We state that requirement for the concatenation combiner of
RFC~10024 and the LAMPS composite ML-KEM combiner at the three pairs
both specify.
The requirement is that the difference keep one sign across the
pairs.
We prove that if the pair moves the difference by less than twice
the smallest absolute difference, then changing the pair cannot
reverse the ranking.
The constant~2 is sharp.
The same ranking holds after every strictly monotone recalibration
of the quantity, even one that differs per pair.
The pair leaves the difference unchanged exactly when the quantity
is additive in pair and combiner.
Since the LAMPS output is a function of the concatenation and the
public values, every quantity that cannot grow under such
post-processing ranks the two combiners the same way at every pair.
This holds against adversaries with quantum side information.
The remaining quantities are settled by measurement.
Emitted length passes with margin, free context bits pass narrowly,
and the Keccak permutation count passes with its ratio exactly at
the sharp threshold.
\end{abstract}

\maketitle

\section{Introduction}
\label{sec:intro}

A post-quantum/traditional hybrid KEM joins a post-quantum KEM
\(\Pi_{\PQ}\) and a traditional KEM \(\Pi_{\Trad}\) with a combiner
\(\Gamma\), written \(\Gamma[\Pi_{\PQ},\Pi_{\Trad}]\) as in
SP~800-227~\cite[\S 4.6]{nist-sp-800-227}.
Two combiners are standardised or nearly so for the same three
pairs.
RFC~10024 concatenates the two component secrets and emits the
concatenation~\cite[\S 4.3]{rfc10024}.
The LAMPS composite ML-KEM draft hashes them together with the
traditional ciphertext, the traditional public key and a fixed
label~\cite[\S 3.4]{draft-composite-kem-24}.
Both are specified at ML-KEM-768 with X25519, ML-KEM-768 with P-256,
and ML-KEM-1024 with P-384.

Any comparison of the two is made at some pair.
A benchmark runs one, a cost model reads one pair's sizes, and an
entropy count reads one pair's secrets.
So a statement of the form \enquote{the LAMPS combiner costs more
than concatenation} has a pair in it whether or not it is written.
The question this paper answers is when such a statement is about
the combiner rather than about the pair at which it was measured.

\paragraph{The requirement}
Write \(d(\Pi)\) for the difference a quantity shows between the
two combiners at the pair \(\Pi\).
Changing the pair cannot reverse which combiner is larger when
\(d\) has one sign on the set of pairs
(\cref{def:claim}).
This is a weaker requirement than asking the pair to move \(d\)
little, and it is the one a ranking needs.

\paragraph{Contributions}
\begin{enumerate}
  \item \Cref{thm:threshold} shows that a bound on how far the pair moves \(d\)
    below twice the smallest \(\lvert d \rvert\) implies the sign
    requirement, the constant~2 is sharp, and the sign requirement
    implies no such bound.
  \item \Cref{thm:invariance} shows that the sign requirement is invariant under
    every strictly monotone recalibration of the quantity, even one
    that differs per pair, and under no larger class.
    The tolerance form is invariant only under affine maps.
    The first is a statement on an ordinal scale, the second on an
    interval scale~\cite[Table~1]{stevens-scales-1946}.
  \item \Cref{thm:additive} shows that the pair leaves \(d\) unchanged exactly
    when the quantity is additive in pair and combiner.
  \item \Cref{thm:bridge,thm:quantum} use that the LAMPS output is a function
    of the concatenation and the public values at every pair, to show
    that every quantity that cannot grow under such post-processing
    ranks the combiners the same way at every pair.
    This covers conditional Shannon and min-entropy, computational
    unpredictability, and side information held by a quantum
    adversary.
  \item \Cref{sec:verdicts} reports the remaining quantities measured at the
    three pairs, where every one keeps its sign, and the Keccak permutation count does so
    with its ratio exactly at the sharp threshold.
\end{enumerate}

\section{Setting}
\label{sec:setting}

\paragraph{Pairs and combiners}
A pair is \(\Pi = (\Pi_{\PQ},\Pi_{\Trad})\), and
\begin{equation*}
  S =
  \left\{
  \begin{array}{l}
    (\mbox{ML-KEM-768}, \mbox{X25519}),\\
    (\mbox{ML-KEM-768}, \mbox{P-256}),\\
    (\mbox{ML-KEM-1024}, \mbox{P-384})
  \end{array}
  \right\}.
\end{equation*}
The component secrets are \(\omega = (\ssPQ, \ssT)\), and the public
values the LAMPS combiner reads are \(u = (\ctT, \pkT)\).
The combiner \(\Gp\) of RFC~10024 emits
\(E_{\Gp}(\Pi)(\omega,u)\), the concatenation of the two secrets in
the order the RFC fixes for the group.
The combiner \(\GL\) emits
\(E_{\GL}(\Pi)(\omega,u) = \SHA(\ssPQ \concat \ssT \concat \ctT
\concat \pkT \concat L_{\Pi})\), with a label \(L_{\Pi}\) fixed by
\(\Pi\)~\cite[\S\S 3.4, 6]{draft-composite-kem-24}.

\paragraph{Quantities}
A quantity is a function \(q \colon \{\Gp,\GL\} \times S \to
\mathbb{R}\), read off \(\Gamma[\Pi_{\PQ},\Pi_{\Trad}]\).
Its glue effect is
\begin{equation*}
  d(\Pi) = q(\GL,\Pi) - q(\Gp,\Pi),
  \qquad
  \gap = \min_{\Pi \in S} \lvert d(\Pi) \rvert .
\end{equation*}
For \(f \colon S \to \mathbb{R}\) write
\(D_{\Pi' \to \Pi} f = f(\Pi) - f(\Pi')\).

\begin{definition}[Claim and falsifier]
\label{def:claim}
The quantity \(q\) satisfies the claim \(P_{3}^{\,q}(S)\) if
\begin{equation*}
  d(\Pi)\, d(\Pi') > 0 \quad \text{for all } \Pi, \Pi' \in S .
\end{equation*}
A falsifier \(F_{3}(q)\) is a pair \(\Pi, \Pi'\) with
\(d(\Pi)\,d(\Pi') \le 0\).
Taking \(\Pi' = \Pi\) shows that the claim implies \(\gap > 0\).
\end{definition}

\begin{definition}[Tolerance ask]
\label{def:ask}
For \(\eta > 0\), the quantity \(q\) satisfies the ask
\(P_{3}^{\,q,\eta}(S)\) if
\begin{equation*}
  \max_{\Pi,\Pi' \in S} \lvert D_{\Pi' \to \Pi}\, d \rvert
  \le \eta \cdot \gap .
\end{equation*}
When \(\gap > 0\), the least such \(\eta\) is
\(\eta^{*} = \max_{\Pi,\Pi'} \lvert D_{\Pi'\to\Pi}\, d \rvert / \gap\).
\end{definition}

\begin{lemma}[Two derivatives]
\label{lem:derivatives}
Let \(\mu_{\theta}\) be the distribution on \(\{\Gp,\GL\}\) with
\(\mu_{\theta}(\GL) = \theta\), and
\(Q(\theta,\Pi) = \mathbb{E}_{\Gamma \sim \mu_{\theta}} q(\Gamma,\Pi)\).
For a distribution \(w\) on \(S\) and \(f \colon S \to \mathbb{R}\),
let \(\bar f(w) = \sum_{\Psi} w(\Psi) f(\Psi)\), and let \(e_{\Pi}\)
be the point mass at \(\Pi\).
\begin{enumerate}
  \item \(\partial_{\theta} Q(\theta,\Pi) = d(\Pi)\) for every
    \(\theta \in [0,1]\).
  \item \(\bar f\bigl(w + t(e_{\Pi} - e_{\Pi'})\bigr) = \bar f(w) + t\,
    D_{\Pi' \to \Pi} f\) for every \(t\) at which the argument is a
    distribution.
  \item The mixed derivative is the interaction contrast, and the two
    orders agree,
    \begin{equation*}
      D_{\Pi' \to \Pi}\, \partial_{\theta} Q
      = q(\GL,\Pi) - q(\Gp,\Pi) - q(\GL,\Pi') + q(\Gp,\Pi')
      = \partial_{\theta}\, D_{\Pi' \to \Pi} Q .
    \end{equation*}
\end{enumerate}
\end{lemma}

\begin{proof}
(1) \(Q(\theta,\Pi) = (1-\theta)\, q(\Gp,\Pi) + \theta\, q(\GL,\Pi)\)
is affine in \(\theta\) with slope \(d(\Pi)\).
(2) \(\bar f\) is linear in \(w\), and
\(\bar f(e_{\Pi} - e_{\Pi'}) = f(\Pi) - f(\Pi')\).
(3) Expand each side with (1) and the definition of \(D\); both equal
the displayed four-term sum.
\end{proof}

So \(d\) is the derivative along the combiner, \(D\) the derivative
along the pair, and \(D\, d\) the mixed derivative.
The ask bounds the mixed derivative by the smallest first derivative.
The claim asks only that the first derivative not change sign.

\section{The quantitative comparison}
\label{sec:quantitative}

The results of this section are elementary.
The claim of \cref{def:claim} is the absence of what clinical
statistics calls a qualitative or crossover interaction.
Gail and Simon write \(\delta_{i}\) for the difference between two
treatments in the \(i\)th subset of patients and call an interaction
qualitative when the \(\delta_{i}\) lie in an orthant of mixed
signs~\cite[p.~362]{gail-simon-1985}.
Their subsets are our pairs and their \(\delta_{i}\) is our
\(d(\Pi)\).
The survival of that notion under monotone
rescaling is known in that literature and in experimental
psychology~\cite{loftus-1978,wagenmakers-2012,berrington-cox-2007}.
We state and prove them for the combiner setting because the
cryptographic literature has not used them, and because each one
decides a question about the two combiners in \cref{sec:verdicts}.

\begin{theorem}[Sharp threshold]
\label{thm:threshold}
Suppose \(\gap > 0\).
\begin{enumerate}
  \item If \(\eta^{*} < 2\), then \(P_{3}^{\,q}(S)\) holds.
  \item If \(P_{3}^{\,q}(S)\) fails, then \(\eta^{*} \ge 2\), and
    \(\eta^{*} = 2\) occurs.
  \item If \(P_{3}^{\,q}(S)\) holds, then
    \(\eta^{*} = \rho - 1\) with
    \(\rho = \max_{\Pi} \lvert d(\Pi) \rvert / \min_{\Pi}
    \lvert d(\Pi) \rvert\).
    In particular every \(\eta^{*} \ge 0\) occurs under the claim, so
    the claim implies no ask.
\end{enumerate}
\end{theorem}

\begin{proof}
(2) If the claim fails and \(\gap > 0\), no \(d(\Pi)\) is zero, so
some \(d(\Pi) > 0 > d(\Pi')\).
Then \(\lvert d(\Pi) - d(\Pi') \rvert = \lvert d(\Pi)\rvert +
\lvert d(\Pi')\rvert \ge 2\gap\), so \(\eta^{*} \ge 2\).
The values \(d = (1,-1)\) on two pairs give \(\eta^{*} = 2\).
(1) is the contrapositive of the first part of (2).
(3) Under the claim all \(d(\Pi)\) share one sign, so
\(\lvert d(\Pi) - d(\Pi') \rvert = \bigl\lvert \lvert d(\Pi)\rvert -
\lvert d(\Pi')\rvert \bigr\rvert\), whose maximum is
\(\max \lvert d \rvert - \min \lvert d \rvert\).
Divide by \(\gap = \min \lvert d \rvert\).
The values \(d = (1, 1 + c)\) give \(\eta^{*} = c\) for every
\(c \ge 0\).
\end{proof}

A criterion of the same shape, stated against one reference setting
rather than symmetrically over \(S\), appears for rankings of
benchmarked methods in~\cite{kendiukhov-2026}.

\begin{proposition}[The gap is needed]
\label{prop:gap}
If \(\gap = 0\), then \(P_{3}^{\,q}(S)\) fails, and for every
\(\eta > 0\) the ask \(P_{3}^{\,q,\eta}(S)\) holds if and only if
\(d \equiv 0\).
\end{proposition}

\begin{proof}
Some \(d(\Pi_{0}) = 0\), and \(d(\Pi_{0})\,d(\Pi_{0}) = 0\).
The ask then reads \(\max \lvert D\,d \rvert \le 0\), so \(d\) is
constant, and the constant is \(d(\Pi_{0}) = 0\).
\end{proof}

So without \(\gap > 0\) the ask certifies exactly the quantities that
do not tell the combiners apart, and certifies them at every
\(\eta\).

\begin{theorem}[Invariance]
\label{thm:invariance}
\leavevmode
\begin{enumerate}
  \item For \(a \ne 0\) and \(b \in \mathbb{R}\), the quantity
    \(aq + b\) has the same \(\eta^{*}\) as \(q\), and satisfies
    \(P_{3}^{\,\cdot,\eta}(S)\) exactly when \(q\) does.
  \item Let \(\varphi_{\Pi} \colon \mathbb{R} \to \mathbb{R}\), one for
    each \(\Pi \in S\), be strictly increasing, or all strictly
    decreasing.
    Then \(q'(\Gamma,\Pi) = \varphi_{\Pi}\bigl(q(\Gamma,\Pi)\bigr)\)
    satisfies \(P_{3}^{\,q'}(S)\) exactly when \(q\) satisfies
    \(P_{3}^{\,q}(S)\).
  \item If \(\varphi \colon \mathbb{R} \to \mathbb{R}\) is not
    strictly monotone, there is a \(q\) on two pairs that satisfies
    the claim while \(\varphi \circ q\) does not.
  \item The ask is not invariant under strictly increasing maps.
\end{enumerate}
\end{theorem}

\begin{proof}
(1) \(d \mapsto a d\), \(D\,d \mapsto a\,D\,d\) and
\(\gap \mapsto \lvert a \rvert \gap\), so both sides of the ask scale
by \(\lvert a \rvert\).
(2) For strictly increasing \(\varphi_{\Pi}\), the sign of
\(\varphi_{\Pi}(y) - \varphi_{\Pi}(x)\) is the sign of \(y - x\), so
\(d'(\Pi)\) has the sign of \(d(\Pi)\) at every \(\Pi\).
If all are strictly decreasing, every sign flips, and the products
\(d'(\Pi)\,d'(\Pi')\) are unchanged.
(3) If \(\varphi(x) = \varphi(y)\) for some \(x < y\), put
\(q(\Gp,\Pi) = x\) and \(q(\GL,\Pi) = y\) at both pairs; the image has
\(\gap = 0\).
Otherwise \(\varphi\) is injective and not monotone, so there are
\(x < y\) with \(\varphi(x) > \varphi(y)\) and \(z < w\) with
\(\varphi(z) < \varphi(w)\).
Put \((x,y)\) at one pair and \((z,w)\) at the other.
Both effects are positive, and their images have opposite signs.
(4) Take \(q = (1, 2)\) at one pair and \((10, 12)\) at the other,
each written \((q(\Gp,\cdot), q(\GL,\cdot))\).
Then \(d = (1, 2)\) and \(\eta^{*} = 1\).
After \(q \mapsto \log q\), \(d' = (\log 2, \log 1.2)\) and
\(\eta^{*} \approx 2.80\), whatever the base.
\end{proof}

So the claim is a statement on an ordinal scale and the ask on an
interval scale, in Stevens's sense~\cite[Table~1]{stevens-scales-1946}.
Part~(2) allows a different calibration at each pair, as when each
pair is measured on its own hardware.
It requires one direction throughout. With \(\varphi_{\Pi}\) the
identity and \(\varphi_{\Pi'}(x) = -x\), two positive effects become
one positive and one negative.

\begin{theorem}[Additivity]
\label{thm:additive}
\(D_{\Pi' \to \Pi}\, d = 0\) for all \(\Pi, \Pi'\) if and only if
there are \(f \colon S \to \mathbb{R}\) and
\(g \colon \{\Gp,\GL\} \to \mathbb{R}\) with
\(q(\Gamma,\Pi) = f(\Pi) + g(\Gamma)\).
The pair \((f,g)\) is unique up to \((f + k, g - k)\), \(k \in
\mathbb{R}\).
\end{theorem}

\begin{proof}
If \(q = f + g\), then \(d(\Pi) = g(\GL) - g(\Gp)\) at every \(\Pi\).
Conversely, if \(d \equiv c\), put \(f(\Pi) = q(\Gp,\Pi)\),
\(g(\Gp) = 0\) and \(g(\GL) = c\).
For uniqueness, \(f + g = f' + g'\) gives \(f(\Pi) - f'(\Pi) =
g'(\Gamma) - g(\Gamma)\) for all \(\Pi\) and \(\Gamma\).
The left side does not depend on \(\Gamma\) and the right side does
not depend on \(\Pi\), so both equal one constant \(k\).
\end{proof}

This is the additive model of the two-way layout, and
additivity is the case in which comparing at one pair is as good
as comparing at all of them, the point Fisher made for factorial
experiments~\cite[\S 37]{fisher-1935} and Jain for computer-systems
measurement~\cite[ch.~16]{jain-1991}.
The count of \(\SHA\) invocations is additive with
\(f = 0\) (\cref{sec:verdicts}).
Additivity of \(q\) itself is stronger than additivity after some
monotone rescaling, which is the subject of conjoint
measurement~\cite{narens-luce-1986}.

\section{The structural comparison}
\label{sec:structural}

\begin{definition}[Factorisation]
\label{def:factor}
\(P_{3}^{\,\mathrm{a}}(\Pi)\) holds if there is a map \(\lambda_{\Pi}\)
with \(E_{\GL}(\Pi)(\omega,u) = \lambda_{\Pi}\bigl(E_{\Gp}(\Pi)(\omega,u),
u\bigr)\) for all \(\omega\) and \(u\).
\end{definition}

\begin{proposition}
\label{prop:factor}
\(P_{3}^{\,\mathrm{a}}(\Pi)\) holds at every \(\Pi \in S\), and
no map recovers \(E_{\Gp}(\Pi)\) from \(E_{\GL}(\Pi)\) and \(u\).
\end{proposition}

\begin{proof}
The two secrets have fixed lengths at each pair, 32 octets for
\(\ssPQ\) and \(\ell_{\Trad} = 32, 32, 48\) octets for
\(\ssT\)~\cite[\S 4.3]{rfc10024}, so the concatenation in either
order is injective in \(\omega\), and any function of \(\omega\) and
\(u\) is a function of the concatenation and \(u\).
Explicitly, at the X25519 pair RFC~10024 places \(\ssPQ\) first and
\(\lambda_{\Pi}(x,u) = \SHA(x \concat \ctT \concat \pkT \concat
L_{\Pi})\).
At the two P-curve pairs it places \(\ssT\) first, and writing the
emission as \(a \concat b\) with \(\lvert a \rvert = \ell_{\Trad}\),
\(\lambda_{\Pi}(a \concat b, u) = \SHA(b \concat a \concat \ctT \concat
\pkT \concat L_{\Pi})\).
For the second claim, the maps are functions on all \((\omega,u)\),
with \(\omega\) ranging over all pairs of strings of the two lengths.
At a fixed \(u\) the concatenation then takes at least \(2^{512}\)
values and the digest at most \(2^{256}\), so no function of the
digest and \(u\) returns the concatenation.
Under the distribution a key exchange actually induces, \(\ssT\) is
determined by \(u\), a point taken up after \cref{thm:bridge}.
\end{proof}

In Blackwell's terms, \(\Gp\) is sufficient for \(\GL\) given
\(u\), meaning that the outcome of \(\GL\) is obtained from the outcome of
\(\Gp\) by a stochastic transformation that does not depend on the
secret~\cite[p.~266]{blackwell-1953}.
The later literature calls \(\GL\) a garbling of \(\Gp\).
Blackwell's Theorem~3 says that sufficiency implies that \(\Gp\) is
more informative, every loss attainable from \(\GL\) being
attainable from \(\Gp\), and the Sherman--Stein theorem gives the
converse for finitely many outcomes~\cite[Thms~3, 5--6]{blackwell-1953}.
Buscemi extends the equivalence to quantum
experiments~\cite{buscemi-2012}.
The direction we use is Theorem~3, stated for the quantities a
cryptographer measures.

\begin{definition}[Monotone under coarsening]
\label{def:monotone}
Let \(Z\) be side information that determines \(u\), so that
\(u = \upsilon(Z)\) for a function \(\upsilon\).
A quantity of the form \(q(\Gamma,\Pi) = \Phi\bigl(P_{E_{\Gamma}(\Pi),
Z}\bigr)\), a functional of the joint law of the output and \(Z\), is
monotone under coarsening given \(Z\) if
\(\Phi\bigl(P_{\lambda(E,\upsilon(Z)), Z}\bigr) \le
\Phi\bigl(P_{E,Z}\bigr)\) for every joint law \(P_{E,Z}\) and every
map \(\lambda\).
\end{definition}

\begin{lemma}[The class]
\label{lem:class}
Each of the following quantities is monotone under coarsening given \(Z\).
\begin{enumerate}
  \item the conditional Shannon entropy \(H(E \mid Z)\);
  \item the average conditional
    min-entropy~\cite[\S 2.4]{dors-2008}
    \begin{equation*}
      \tilde H_{\infty}(E \mid Z) = -\log \sum_{z} P_{Z}(z) \max_{e}
      P_{E \mid Z}(e \mid z) ;
    \end{equation*}
  \item \(\log \max_{z} \lvert \operatorname{supp} P_{E \mid Z = z}
    \rvert\);
  \item for a class \(\mathcal{A}\) of predictors closed under
    post-composition with \(\lambda\), the unpredictability
    \(-\log \max_{A \in \mathcal{A}} \Pr[A(Z) = E]\).
\end{enumerate}
The unconditional entropy \(H(E)\) is not.
\end{lemma}

\begin{proof}
Fix \(z\) and write \(\lambda_{z} = \lambda(\cdot, \upsilon(z))\), a
function of \(E\) alone.
(1) \(H(\lambda_{z}(E) \mid Z = z) \le H(E \mid Z = z)\), since a
function does not increase Shannon entropy; average over \(z\).
(2) \(\max_{v} P(\lambda_{z}(E) = v \mid z) = \max_{v}
\sum_{e : \lambda_{z}(e) = v} P(e \mid z) \ge \max_{e} P(e \mid z)\).
(3) The support of \(\lambda_{z}(E)\) given \(z\) is the image of the
support of \(E\).
(4) If \(A\) predicts \(E\) from \(Z\), then
\(A'(Z) = \lambda(A(Z), \upsilon(Z))\) lies in \(\mathcal{A}\) and is
correct whenever \(A\) is.
For \(H(E)\), let \(E\) be constant, \(Z = u\) a uniform bit, and
\(\lambda(e,u) = u\); then \(H(E) = 0\) and
\(H(\lambda(E,u)) = 1\).
\end{proof}

Item~(4) with \(\mathcal{A}\) the efficient algorithms, and \(\lambda\)
efficient as \(\SHA\) is, is the operational quantity for an
eavesdropper, namely what a bounded adversary seeing the transcript cannot
predict.
Hsiao, Lu and Reyzin define unpredictability entropy from that
predicting probability: a distribution has unpredictability entropy
at least \(k\) when every circuit of the stated size predicts it
with probability at most \(2^{-k}\)~\cite[Def.~7 and
Remark~3]{hsiao-lu-reyzin-2007}.
Pseudoentropy is not in the class.
H{\aa}stad, Impagliazzo, Levin and Luby define computational entropy
by indistinguishability from an efficiently samplable distribution
of Shannon entropy at least the stated
amount~\cite[Def.~3.7]{hill-1999}.
Hsiao, Lu and Reyzin call the min-entropy form HILL
entropy~\cite[Def.~1]{hsiao-lu-reyzin-2007}.
A pseudorandom generator is computationally indistinguishable from
the uniform distribution on a longer string, so it is a
pseudoentropy generator: the computational entropy of the output
exceeds the length of the seed~\cite[Defs.~3.7--3.8]{hill-1999}.

\begin{theorem}[Structure fixes the sign]
\label{thm:bridge}
If \(P_{3}^{\,\mathrm{a}}(\Pi)\) holds at every \(\Pi \in S\) and
\(q\) is monotone under coarsening given \(Z\), then \(d(\Pi) \le 0\)
at every \(\Pi \in S\).
If moreover \(\gap > 0\), then \(P_{3}^{\,q}(S)\) holds and \(\Gp\)
measures larger at every pair.
\end{theorem}

\begin{proof}
At each \(\Pi\), \(E_{\GL}(\Pi) = \lambda_{\Pi}(E_{\Gp}(\Pi),
\upsilon(Z))\), so \(q(\GL,\Pi) \le q(\Gp,\Pi)\).
With \(\gap > 0\) every \(d(\Pi)\) is strictly negative.
\end{proof}

By \cref{prop:factor} the hypothesis holds at \(S\), so for every
quantity in \cref{lem:class} the two combiners are ranked the same
way at all three pairs, without measuring them.
The theorem does not supply \(\gap > 0\).
Information-theoretically, given \(u\) alone the traditional secret
is determined by the two public values, so \(H(E_{\Gp}(\Pi) \mid U)
= H(\ssPQ \mid U)\), and \(E_{\GL}(\Pi)\) is
\(h_{u}(\ssPQ)\) for a hash \(h_{u}\) of 256-bit inputs to 256-bit
outputs.
The inequality is strict if \(h_{u}\) is not injective on the support
of \(\ssPQ\).
A random function on \(2^{256}\) points is injective only with
negligible probability, so in the random-oracle model the inequality
is strict.
For \(\SHA\) itself, strictness is not proved.

\begin{theorem}[Quantum side information]
\label{thm:quantum}
Let \(\rho_{EZQ} = \sum_{e,z} P(e,z)\, \lvert e \rangle\langle e
\rvert \otimes \lvert z \rangle\langle z \rvert \otimes
\rho_{Q}^{e,z}\), classical on \(E\) and \(Z\), and let
\(F = \lambda(E, \upsilon(Z))\).
Then
\begin{equation*}
  H(F \mid ZQ) \le H(E \mid ZQ)
  \quad\text{and}\quad
  H_{\min}(F \mid ZQ) \le H_{\min}(E \mid ZQ).
\end{equation*}
So \cref{thm:bridge} holds for these two quantities against an
adversary whose quantum system \(Q\) is correlated in any way with
the secrets and the public values.
\end{theorem}

\begin{proof}
Append to \(\rho_{EZQ}\) a classical register holding \(F\).
Since \(F\) is a function of the classical \(E\) and \(Z\), the
extended state has the same spectrum, so \(H(EF \mid ZQ) = H(E \mid
ZQ)\).
By the chain rule \(H(EF \mid ZQ) = H(F \mid ZQ) + H(E \mid FZQ)\),
and \(H(E \mid FZQ) \ge 0\) because \(E\) is classical. For a
cq-state \(\sum_{e} p_{e} \lvert e\rangle\langle e\rvert \otimes
\sigma_{e}\), the Holevo quantity of the ensemble is
\(\chi = S(\sum_e p_e \sigma_e) - \sum_e p_e S(\sigma_e)\), equal
to the mutual information between the classical register and the
quantum system~\cite[\S 12.1.3]{watrous-tqi-2011}.
Thus \(H(E \mid B) = H(p) - \chi\), and \(\chi \le H(p)\) because
\(H(E \mid B) \ge 0\).
For the min-entropy, \(H_{\min}(X \mid B) = -\log
p_{\mathrm{guess}}(X \mid B)\)~\cite{krs-2009}, and a measurement that
guesses \(E\) from \(ZQ\) followed by \(e \mapsto
\lambda(e,\upsilon(z))\) guesses \(F\) at least as often.
This is the case \(\varepsilon = 0\) of~\cite[Prop.~6.20]{tomamichel-2016}.
\end{proof}

The classical register matters.
For a maximally entangled pair, \(H(E \mid Q) = -1\), and the step
\(H(E \mid FZQ) \ge 0\) fails.
In the hybrid KEM the secrets and the public values are classical
strings, so the hypothesis holds.

\section{The three pairs}
\label{sec:verdicts}

The sizes below are pinned against RFC~10024 \S 4.3, LAMPS draft-24
\S\S 4 and 6, RFC~7748 and SP~800-186.
The traditional ciphertext and public key are 32, 65 and 97 octets.
The labels are 6, 13 and 14 octets.
So \(\GL\) hashes 134, 207 and 288 octets.

\begin{center}
\begin{tabular}{lrrrrl}
  \toprule
  & \multicolumn{3}{c}{\(d(\Pi)\)} & & \\
  \cmidrule(lr){2-4}
  quantity & X25519 & P-256 & P-384 & \(\eta^{*}\) & claim \\
  \midrule
  \(\SHA\) invocations & \(1\) & \(1\) & \(1\) & \(0\) & holds \\
  emitted octets & \(-32\) & \(-32\) & \(-48\) & \(0.5\) & holds \\
  free context bits & \(-560\) & \(-1144\) & \(-1664\) & \(1.971\) &
    holds \\
  Keccak permutations & \(1\) & \(2\) & \(3\) & \(2\) & holds \\
  \Cref{lem:class} class & \(\le 0\) & \(\le 0\) & \(\le 0\) &
    --- & if \(\gap > 0\) \\
  \bottomrule
\end{tabular}
\end{center}

The last row rests on \cref{thm:bridge}, which fixes the sign by
structure, and the claim follows when \(\gap > 0\).
Invocations are additive (\cref{thm:additive}).
Emitted length passes the ask at \(\eta = 1/2\).
Free context bits count the octets of \(\ctT\), \(\pkT\) and
\(L_{\Pi}\) that \(\Gp\) leaves outside its output, times eight; they
pass with \(\eta^{*} = 1104/560\).
The permutation count is the instructive case.
SHA3-256 absorbs 136 octets per Keccak permutation, and with padding
the three inputs need 1, 2 and 3 permutations, while \(\Gp\) calls
none.
The sign is constant, so the claim holds.
Yet \(\rho = 3\), so \(\eta^{*} = 2\) by \cref{thm:threshold}(3), and
no ask below the sharp threshold certifies it.
At X25519 the input sits one octet below a block boundary, so an X25519 label
two octets longer would give \(d = (2,2,3)\) and \(\eta^{*} = 0.5\).
An energy model proportional to permutations inherits these values.
Measured energy is not reported.
Latency is not a quantity here, because a handshake measurement
contains the TLS key schedule as well as the combiner.

The lemmas and theorems are checked on random instances by the
script \path{tools/variational-check/theorems_check.py}.
A pass checks the arithmetic of those statements.
It is not a security proof.

\section{Related work}
\label{sec:related}

\paragraph{Comparing combiners}
We found no work that compares two hybrid KEM combiners at more than
one component pair, states that such a comparison is relative to the
pair, or reports a ranking that reverses across pairs.
That a combiner's cost depends on its components was noted when
KEM combiners were introduced.
Giacon, Heuer and Poettering give a standard-model combiner that
passes over the ciphertext vector once per component, and write
\enquote{Whether this is affordable or not depends on the particular
application and the size of the KEM ciphertexts (which might be large
for post-quantum KEMs)}~\cite[\S 1.1]{giacon-kem-combiners-2018}.
Measured comparisons of combiners nonetheless hold a single pair.
Panther compares six combiners at FrodoKEM-976 with
ML-KEM-768~\cite{panther-2026}, and the comparisons below use
ML-KEM-768 with X25519.
A systematisation of combiner adoption ranks seven combiner families
by measured latency for the \enquote{combiner step only; KEM
excluded}, with a 32-byte output key~\cite[App.~D, Table~15]{sok-combiners-2026},
so the components do not enter the measurement at all.
\Cref{sec:verdicts} shows that for a hash-based combiner they do,
through the block boundaries of the sponge.
Gupta and Rana compare a plain and a transcript-bound combiner that
\enquote{share one code path and differ only in the key-schedule and
confirmation-tag inputs, so that any measured difference is
attributable to transcript binding alone}~\cite[\S 7.1]{gupta-rana-2026},
which is the attribution premise of this paper stated at one pair.
The X-Wing draft compares itself to a generic combiner instantiated
at the same pair and finds it \enquote{more performant, not hashing
in the ML-KEM-768 ciphertext}~\cite[\S 1.5.2]{draft-xwing-11}, a
claim that cannot be stated without naming the pair.
The Chempat draft records a pair-relative fact about security rather
than measurement, that \enquote{X-Wing's combiner does not extend securely
to other KEM combinations}~\cite[\S 3]{draft-chempat-04}.
Benchmarks that span pairs~\cite{paquin-2020} hold the combiner fixed
and vary the components, the opposite design.
Poettering and Rösler's comparison of AEAD combiners is already
defined only where every combiner admits the
components~\cite[Table~1]{poettering-roesler-aead-2020}.

\paragraph{Qualitative interaction}
The claim of \cref{def:claim} is the absence of a crossover
interaction in the sense of Gail and Simon, who also say why the
distinction matters.
\enquote{Because there is usually no self-evidently appropriate scale
of response measurement, quantitative interactions are to be expected,
but they may not be important clinically}~\cite[p.~362]{gail-simon-1985}.
That is the reason this paper rests the claim on the sign and treats
\(\eta^{*}\) as a margin.
That a crossover survives every monotone rescaling while a
non-crossover interaction may not is the subject of
\cite{loftus-1978,wagenmakers-2012}; in the words of
\cite[p.~4]{berrington-cox-2007}, \enquote{removable interactions are
inconsistent with average effect reversal}.
\Cref{thm:invariance} is that fact, with per-pair calibrations
allowed and the class of maps shown to be exact.

\paragraph{Comparison of experiments}
\Cref{thm:bridge} is the easy direction of Blackwell's
theorem~\cite[Thm~3]{blackwell-1953}, read for cryptographic
quantities.
Its quantum counterpart is Buscemi's~\cite{buscemi-2012}, and the
min-entropy statement of \cref{thm:quantum} is a case of
\cite[Prop.~6.20]{tomamichel-2016}.
The post-processing theorem of differential privacy has the same
shape~\cite[Prop.~2.1]{dwork-roth-2014}.
We found no work that orders combiners by garbling.

\paragraph{Fixing the basis}
Kolmogorov met a basis-relative quantity in defining complexity and
judged it usable because reasonable variants diverge \enquote{by
hundreds, and not by tens of thousands, of bits}~\cite[p.~10]{kolmogorov1965}.
Trakhtenbrot listed what the claim that one algorithm is more
efficient than another leaves
open~\cite[pp.~393--394]{trakhtenbrot1984}.
Goldwasser and Kalai object that falsifiability alone admits
assumptions \enquote{that are construction
dependent}~\cite[p.~506]{goldwasser-kalai-assumptions-2016}.
Stevens fixed the vocabulary of admissible
transformations~\cite{stevens-scales-1946}.

\section{Conclusion}
\label{sec:conclusion}

A ranking of two hybrid KEM combiners is about the combiners when
no component pair reverses which one is larger.
For RFC~10024 concatenation and the LAMPS combiner at the three
pairs both specify, every measured quantity keeps one sign.
For every quantity that cannot grow under post-processing given
the public values, including against quantum side information,
structure gives a difference that is never positive.
A strict ranking then needs \(\gap > 0\), which is not proved for
\(\SHA\).
The remaining quantities are settled by measurement.
The tolerance form of the requirement is not robust in the same way.
It depends on an interval scale, and on the permutation count it sits
exactly at its sharp threshold, one octet of label length away from
passing with room.
For comparisons of combiners we therefore recommend reporting the
sign of the effect at every pair, and \(\eta^{*}\) only as a margin.

It remains open whether some quantity at a standardised pair
reverses the ranking.
Such a quantity would be a measured case of a pair-relative
combiner comparison.

\printbibliography

@misc{rfc10024,
  author       = {Kwiatkowski, Krzysztof and Kampanakis, Panos
                  and Westerbaan, Bas E. and Stebila, Douglas},
  title        = {Post-Quantum Traditional ({PQ/T}) Hybrid Key
                  Agreement Mechanisms for {TLS} 1.3},
  howpublished = {RFC 10024},
  month        = aug,
  year         = {2026},
  doi          = {10.17487/RFC10024},
  url          = {https://www.rfc-editor.org/info/rfc10024},
  note         = {Section 4.3 specifies shared-secret order.
                  Section 6 states that the security analysis
                  relies crucially on the {TLS} 1.3 message
                  transcript}
}

@misc{draft-composite-kem-24,
  author       = {Ounsworth, Mike and Gray, John and Pala, Massimiliano
                  and Klau{\ss}ner, Jan and Fluhrer, Scott},
  title        = {Composite {ML-KEM} for Use in {X.509} Public Key
                  Infrastructure},
  howpublished = {Internet-Draft draft-ietf-lamps-pq-composite-kem-24},
  month        = dec,
  year         = {2026},
  note         = {Work in progress. Pinned at revision 24,
                  4~December 2026. {IESG} state: {RFC} Editor
                  queue. Not an {RFC}},
  url          = {https://datatracker.ietf.org/doc/draft-ietf-lamps-pq-composite-kem/24/}
}

@techreport{nist-sp-800-227,
  author      = {Alagic, Gorjan and Barker, Elaine and Chen, Lily
                 and Moody, Dustin and Robinson, Angela
                 and Silberg, Hamilton and Waller, Noah},
  title       = {Recommendations for Key-Encapsulation Mechanisms},
  institution = {National Institute of Standards and Technology},
  type        = {NIST Special Publication},
  number      = {800-227},
  month       = sep,
  year        = {2025},
  doi         = {10.6028/NIST.SP.800-227},
  url         = {https://doi.org/10.6028/NIST.SP.800-227}
}

@inproceedings{giacon-kem-combiners-2018,
  author    = {Giacon, Federico and Heuer, Felix and
               Poettering, Bertram},
  title     = {{KEM} Combiners},
  booktitle = {Public-Key Cryptography --- {PKC} 2018, Part I},
  series    = {Lecture Notes in Computer Science},
  volume    = {10769},
  pages     = {190--218},
  publisher = {Springer},
  year      = {2018},
  doi       = {10.1007/978-3-319-76578-5_7},
  url       = {https://eprint.iacr.org/2018/024},
  note      = {Page numbers refer to the full version,
               Cryptology ePrint Archive Paper 2018/024}
}

@article{kolmogorov1965,
  author    = {Kolmogorov, A. N.},
  title     = {Three Approaches to the Definition of the Quantity
               of Information},
  journal   = {Problemy Peredachi Informatsii},
  volume    = {1},
  number    = {1},
  pages     = {3--11},
  year      = {1965},
  language  = {russian},
  note      = {Page numbers and quotations refer to the Russian
               original; translations are ours. An English
               translation appeared as
               \emph{International Journal of Computer
               Mathematics} \textbf{2} (1968) 157--168}
}

@article{trakhtenbrot1984,
  author    = {Trakhtenbrot, B. A.},
  title     = {A Survey of {R}ussian Approaches to
               \emph{Perebor} (Brute-Force Search) Algorithms},
  journal   = {Annals of the History of Computing},
  volume    = {6},
  number    = {4},
  pages     = {384--400},
  year      = {1984},
  doi       = {10.1109/MAHC.1984.10036}
}

@article{poettering-roesler-aead-2020,
  author  = {Poettering, Bertram and R{\"o}sler, Paul},
  title   = {Combiners for {AEAD}},
  journal = {IACR Transactions on Symmetric Cryptology},
  volume  = {2020},
  number  = {1},
  pages   = {121--143},
  year    = {2020},
  doi     = {10.13154/tosc.v2020.i1.121-143},
  url     = {https://eprint.iacr.org/2020/232},
  note    = {Page and table numbers refer to the full version,
             Cryptology ePrint Archive Paper 2020/232}
}

@inproceedings{goldwasser-kalai-assumptions-2016,
  author    = {Goldwasser, Shafi and Kalai, Yael Tauman},
  title     = {Cryptographic Assumptions: A Position Paper},
  booktitle = {Theory of Cryptography --- {TCC} 2016-A, Part I},
  series    = {Lecture Notes in Computer Science},
  volume    = {9562},
  pages     = {505--522},
  publisher = {Springer},
  year      = {2016},
  doi       = {10.1007/978-3-662-49096-9_21}
}

@misc{draft-xwing-11,
  author       = {Connolly, Deirdre and Schwabe, Peter and
                  Westerbaan, Bas},
  title        = {{X-Wing}: General-Purpose Hybrid Post-Quantum {KEM}},
  howpublished = {Internet-Draft draft-connolly-cfrg-xwing-kem-11},
  month        = sep,
  year         = {2026},
  note         = {Work in progress. {CFRG}; not an {RFC}.
                  23~September 2026},
  url          = {https://datatracker.ietf.org/doc/draft-connolly-cfrg-xwing-kem/11/}
}

@article{stevens-scales-1946,
  author  = {Stevens, S. S.},
  title   = {On the Theory of Scales of Measurement},
  journal = {Science},
  volume  = {103},
  number  = {2684},
  pages   = {677--680},
  year    = {1946},
  doi     = {10.1126/science.103.2684.677},
  note    = {Table~1, p.~678, gives the interval scale's group as the
             general linear group \(x' = ax + b\)}
}

@article{gail-simon-1985,
  author  = {Gail, M. and Simon, R.},
  title   = {Testing for Qualitative Interactions between Treatment Effects and Patient Subsets},
  journal = {Biometrics},
  volume  = {41},
  number  = {2},
  pages   = {361--372},
  year    = {1985},
  doi     = {10.2307/2530862}
}

@article{loftus-1978,
  author  = {Loftus, Geoffrey R.},
  title   = {On Interpretation of Interactions},
  journal = {Memory \& Cognition},
  volume  = {6},
  number  = {3},
  pages   = {312--319},
  year    = {1978},
  doi     = {10.3758/BF03197461}
}

@article{wagenmakers-2012,
  author  = {Wagenmakers, Eric-Jan and Krypotos, Angelos-Miltiadis and Criss, Amy H. and Iverson, Geoff},
  title   = {On the Interpretation of Removable Interactions: A Survey of the Field 33 Years after {Loftus}},
  journal = {Memory \& Cognition},
  volume  = {40},
  pages   = {145--160},
  year    = {2012},
  doi     = {10.3758/s13421-011-0158-0}
}

@article{berrington-cox-2007,
  author  = {Berrington de Gonz{\'a}lez, Amy and Cox, D. R.},
  title   = {Interpretation of Interaction: A Review},
  journal = {The Annals of Applied Statistics},
  volume  = {1},
  number  = {2},
  pages   = {371--385},
  year    = {2007},
  doi     = {10.1214/07-AOAS124},
  note    = {Read as arXiv:0712.1106; page cited is the arXiv page}
}

@misc{kendiukhov-2026,
  author  = {Kendiukhov, Ihor},
  title   = {Quantifying Ranking Instability across Evaluation Protocol Axes in Gene Regulatory Network Benchmarking},
  year    = {2026},
  eprint  = {2603.03493},
  archivePrefix = {arXiv}
}

@article{narens-luce-1986,
  author  = {Narens, Louis and Luce, R. Duncan},
  title   = {Measurement: The Theory of Numerical Assignments},
  journal = {Psychological Bulletin},
  volume  = {99},
  number  = {2},
  pages   = {166--180},
  year    = {1986},
  doi     = {10.1037/0033-2909.99.2.166}
}

@book{fisher-1935,
  author    = {Fisher, R. A.},
  title     = {The Design of Experiments},
  publisher = {Oliver and Boyd},
  address   = {Edinburgh},
  year      = {1935}
}

@book{jain-1991,
  author    = {Jain, Raj},
  title     = {The Art of Computer Systems Performance Analysis},
  publisher = {Wiley},
  address   = {New York},
  year      = {1991}
}

@article{blackwell-1953,
  author  = {Blackwell, David},
  title   = {Equivalent Comparisons of Experiments},
  journal = {The Annals of Mathematical Statistics},
  volume  = {24},
  number  = {2},
  pages   = {265--272},
  year    = {1953},
  doi     = {10.1214/aoms/1177729032}
}

@article{buscemi-2012,
  author  = {Buscemi, Francesco},
  title   = {Comparison of Quantum Statistical Models: Equivalent Conditions for Sufficiency},
  journal = {Communications in Mathematical Physics},
  volume  = {310},
  pages   = {625--647},
  year    = {2012},
  doi     = {10.1007/s00220-012-1421-3},
  eprint  = {1004.3794},
  archivePrefix = {arXiv}
}

@article{dors-2008,
  author  = {Dodis, Yevgeniy and Ostrovsky, Rafail and Reyzin, Leonid and Smith, Adam},
  title   = {Fuzzy Extractors: How to Generate Strong Keys from Biometrics and Other Noisy Data},
  journal = {SIAM Journal on Computing},
  volume  = {38},
  number  = {1},
  pages   = {97--139},
  year    = {2008},
  doi     = {10.1137/060651380},
  eprint  = {cs/0602007},
  archivePrefix = {arXiv}
}

@article{krs-2009,
  author  = {K{\"o}nig, Robert and Renner, Renato and Schaffner, Christian},
  title   = {The Operational Meaning of Min- and Max-Entropy},
  journal = {IEEE Transactions on Information Theory},
  volume  = {55},
  number  = {9},
  pages   = {4337--4347},
  year    = {2009},
  doi     = {10.1109/TIT.2009.2025545},
  eprint  = {0807.1338},
  archivePrefix = {arXiv}
}

@book{tomamichel-2016,
  author    = {Tomamichel, Marco},
  title     = {Quantum Information Processing with Finite Resources: Mathematical Foundations},
  series    = {SpringerBriefs in Mathematical Physics},
  volume    = {5},
  publisher = {Springer},
  year      = {2016},
  doi       = {10.1007/978-3-319-21891-5},
  eprint    = {1504.00233},
  archivePrefix = {arXiv}
}

@article{dwork-roth-2014,
  author  = {Dwork, Cynthia and Roth, Aaron},
  title   = {The Algorithmic Foundations of Differential Privacy},
  journal = {Foundations and Trends in Theoretical Computer Science},
  volume  = {9},
  number  = {3--4},
  pages   = {211--407},
  year    = {2014},
  doi     = {10.1561/0400000042}
}

@misc{gupta-rana-2026,
  author  = {Gupta, Bhanwar and Rana, Sanjeev},
  title   = {Transcript-Bound Combiners for Downgrade-Resilient Hybrid Post-Quantum Key Establishment: Definition, Proof, and Embedded-Device Cost},
  year    = {2026},
  eprint  = {2609.21273},
  archivePrefix = {arXiv}
}

@misc{draft-chempat-04,
  author  = {Josefsson, Simon},
  title   = {Chempat: Generic Instantiated {PQ/T} Hybrid Key Encapsulation Mechanisms},
  howpublished = {Internet-Draft draft-josefsson-chempat-04},
  year    = {2025},
  url     = {https://datatracker.ietf.org/doc/draft-josefsson-chempat/04/}
}

@inproceedings{paquin-2020,
  author    = {Paquin, Christian and Stebila, Douglas and Tamvada, Goutam},
  title     = {Benchmarking Post-Quantum Cryptography in {TLS}},
  booktitle = {Post-Quantum Cryptography -- PQCrypto 2020},
  series    = {LNCS},
  volume    = {12100},
  pages     = {72--91},
  publisher = {Springer},
  year      = {2020},
  doi       = {10.1007/978-3-030-44223-1_5}
}

@misc{panther-2026,
  author  = {Palaniswamy, Basker and Palmieri, Paolo},
  title   = {Panther: Robust Hybrid {KEM} Combiners via Structural Splicing},
  howpublished = {Cryptology ePrint Archive, Paper 2026/781},
  year    = {2026},
  url     = {https://eprint.iacr.org/2026/781}
}

@article{hill-1999,
  author  = {H{\aa}stad, Johan and Impagliazzo, Russell
             and Levin, Leonid A. and Luby, Michael},
  title   = {A Pseudorandom Generator from Any One-Way Function},
  journal = {SIAM Journal on Computing},
  volume  = {28},
  number  = {4},
  pages   = {1364--1396},
  year    = {1999},
  note    = {Definition and page numbers refer to the journal
             reprint archived as a checking copy. Definition~3.7
             is computational entropy. The paragraph after
             Definition~3.8 states that a pseudorandom generator
             is a pseudoentropy generator}
}

@inproceedings{hsiao-lu-reyzin-2007,
  author    = {Hsiao, Chun-Yuan and Lu, Chi-Jen and Reyzin, Leonid},
  title     = {Conditional Computational Entropy, or Toward
               Separating Pseudoentropy from Compressibility},
  booktitle = {Advances in Cryptology --- {EUROCRYPT} 2007},
  series    = {Lecture Notes in Computer Science},
  volume    = {4515},
  pages     = {169--186},
  publisher = {Springer},
  year      = {2007},
  doi       = {10.1007/978-3-540-72540-4_10},
  url       = {https://www.cs.bu.edu/~reyzin/papers/entropy.pdf},
  note      = {Definition numbers refer to the author copy dated
               10~March 2007. Definition~1 is HILL entropy.
               Definition~7 and Remark~3 are unpredictability
               entropy}
}

@misc{watrous-tqi-2011,
  author       = {Watrous, John},
  title        = {Theory of Quantum Information notes, Lecture 12:
                  Holevo's theorem and Nayak's bound},
  howpublished = {University of Waterloo lecture notes},
  year         = {2011},
  url          = {https://cs.uwaterloo.ca/~watrous/TQI-notes/TQI-notes.12.pdf},
  note         = {Last updated 26~October 2011. Section~12.1.3
                  defines the Holevo quantity and writes
                  \(\chi(E) = S(A:X)\) with \(S(A) = H(p)\)}
}

@misc{sok-combiners-2026,
  author  = {Bafouetila, Merland Chrislain Chadrel and Bkakria, Anis},
  title   = {Why Optimal Cryptographic Combiners Do Not Get Deployed: Security, Complexity, and Adoption of Hybrid {KEMs}},
  howpublished = {Cryptology ePrint Archive, Paper 2026/1754},
  year    = {2026},
  url     = {https://eprint.iacr.org/2026/1754}
}
\end{document}